\documentclass{aa}
\usepackage{graphicx,booktabs,amsmath,amssymb,mathtools,mathptmx}
\usepackage{microtype}
\usepackage{url}
\newcommand{\mas}{\mathrm{mas}}
\newcommand{\yr}{\mathrm{yr}}

\begin{document}
\title{Probing the optical astrometric stability of ICRF3 active galactic nuclei with Gaia DR4 epoch astrometry}
\author{
        Shilong Liao\inst{1,2}
        \thanks{Corresponding author: shilongliao@shao.ac.cn}
            \and
        Qi Xu\inst{1,2}
            \and
        Qiqi Wu\inst{1,2}
            \and
        Ye Ding\inst{1,2}
            \and
        Keyu Zhu\inst{1,2}
                    \and
        Shangyu Wen\inst{1,2}
    \and
        Zhaoxiang Qi\inst{1,2}
    }

    \institute{
        Shanghai Astronomical Observatory, Chinese Academy of Sciences, 80 Nandan Road, Shanghai 200030, PR China.
    \and
        School of Astronomy and Space Sciences, University of Chinese Academy of Sciences, No. 19(A) Yuquan Road, Beijing 100049, PR China.
    }
\abstract
{Active galactic nuclei (AGNs) are used to connect the optical and radio celestial reference frames, but changes in their unresolved optical emission can move the measured photocentre. Catalogue positions alone cannot show whether this happens during the Gaia mission.}
{We use Gaia DR4 epoch astrometry to measure smooth changes in the optical positions of AGNs identified with ICRF3 S/X sources, and examine the effects on reference-frame work.}
{We refit individual along-scan CCD measurements for 3113 sources, including position, proper motion, parallax, and scan-angle terms. We compare models with and without two quadratic position terms, examine fixed and free parallax solutions, and test the effect of the scan-angle model. We assess statistical significance using simulations with real observation times and scanning directions, keeping separate noise-calibration and validation samples.}
{The median fitted acceleration amplitude is $0.157\,\mas\,\yr^{-2}$, corresponding to a geometric endpoint displacement of $0.497$ mas over each source's usable time span. Both figures include measurement noise and therefore are not estimates of intrinsic AGN motion. Adding quadratic terms changes the fitted position at the reference epoch by a median of $0.173$ mas and proper motion by $0.023\,\mas\,\yr^{-1}$. We identify 259 ICRF3 defining sources in the sample. The original bootstrap gives 81 sources with $p<0.01$, but its null probabilities are not adequately calibrated. A cluster-robust test also fails a nominal $\chi^2$ calibration; after separate simulation calibration, the validation false-positive rate is approximately 1\% under each of three assumed noise models. No individual acceleration can yet be claimed as a secure detection.}
{Gaia DR4 CCD astrometry places useful, quantitative constraints on smooth optical position changes and shows their potential effect on fitted catalogue parameters. Reliable classification of individual reference sources requires better calibration of correlations between Gaia observations.}
\maketitle

\section{Introduction}\label{sec:intro}
The optical and radio celestial reference frames are realised by the measured positions of extragalactic sources \citep{Mignard2016,GaiaCRF3}. ICRF3 relies on VLBI positions of compact radio sources \citep{Charlot2020}, while \textit{Gaia} provides an optical frame based on quasars \citep{GaiaCRF3}. The connection is sensitive to differences in source structure and to the quality of both astrometric catalogues \citep{Petrov2019,PetrovKovalev2025}. Linking them requires objects whose measured positions can be understood at both wavelengths. This is more difficult than treating an AGN as a fixed point. Radio structure can affect the VLBI reference position, and optical emission from the accretion region, host galaxy, or jet can change the image centroid \citep{Kovalev2017,Plavin2019}.

Photocentre variability has been considered in models of quasar structure \citep{Popovic2012} and in \textit{Gaia}-based searches for unresolved and multiple AGNs \citep{Hwang2020}. In particular, variability in an unresolved optical component can shift the measured centroid without implying that the central black hole has accelerated. Related radio--optical studies have linked large positional offsets to VLBI jet directions \citep{Kovalev2017,Plavin2019,Plavin2022}. Gaia DR3 identified large numbers of variable AGNs \citep{Carnerero2023}, but a photometric variation need not correspond to a measurable astrometric shift. Conversely, an apparently ordinary mean position and proper motion do not exclude excursions during the observing interval. Individual Gaia along-scan (AL) measurements are needed to address this question directly.

A competing explanation is observational. A partially resolved or asymmetric source can have a scan-angle-dependent centroid, and the changing \textit{Gaia} scanning direction may imitate a time variation \citep{Holl2023}. The along-scan image location depends on the calibrated line-spread function and the source profile \citep{Rowell2021}, while the global astrometric solution includes instrument- and attitude-dependent terms \citep{Lindegren2021}. Such effects must be distinguished from a displacement that is consistent with a change in the sky-plane photocentre. The individual-CCD measurements are valuable because they retain observation time, scanning direction, and measurement uncertainty. Several CCD measurements during one field-of-view transit, however, are not fully independent.

We examine the optical astrometry of the ICRF3 S/X counterparts using Gaia DR4 epoch data (Gaia Collaboration, et al., 2026). This first paper concentrates on the lowest-order non-linear term: a quadratic change in sky position. It is a useful description of curvature over a finite observing interval, not a physical constant-acceleration model for an AGN jet. We first establish the distribution of the fitted terms and their effect on standard astrometric parameters. We then test sensitivity to parallax, scan geometry, and correlated errors. Finally, we examine the defining sources of ICRF3 and the consequences for the optical reference frame. A separate study can compare optical and radio epoch positions directly.

\section{Gaia epoch measurements and source selection}\label{sec:data}
We selected the 3142 S/X-band counterparts from the ICRF3--Gaia DR4 association table, without mixing the S/X, K, and X/Ka realizations. Of these, 3114 have usable epoch files and 3113 pass the fitting requirements. Five of these 3113 have invalid catalogue $G$ values (four zeros and one value above 100 mag); they are retained for positional analysis but excluded from magnitude-stratified comparisons, which use 3108 objects. The associated observations cover roughly 66 months; the median usable span is 5.07 yr. The 3113 sources have a median of 70 field-of-view transits. Cross-identification uses the source identifiers and IERS designation in the association table, not rounded source names.

Each individual-CCD file contains \texttt{centroidPosAl}, \texttt{centroidPosErrorAl}, \texttt{scanPosAngle}, \texttt{parallaxFactorAl}, \texttt{obsTimeTcb}, and source-specific local-plane reference coordinates \texttt{ra0} and \texttt{dec0}. The AL measurement is a displacement in this local plane, not an absolute right ascension or declination. The time variable used in our fits, \texttt{relative\_time\_year}, is measured relative to J2017.5 and checked against the recorded TCB timestamps. The supplied parallax factor is used with its native sign. The Gaia epoch product already incorporates the mission's astrometric calibration and observational modelling \citep{Lindegren2021,Rowell2021}; we do not reapply aberration or gravitational-deflection corrections. The exact observational definitions follow the DR4 epoch-data documentation. The validation literature for earlier \textit{Gaia} releases illustrates why residual calibration effects must be distinguished from intrinsic source motion \citep{Fabricius2021,LindegrenParallax2021}.

\begin{figure*}
\centering\includegraphics[width=.88\textwidth]{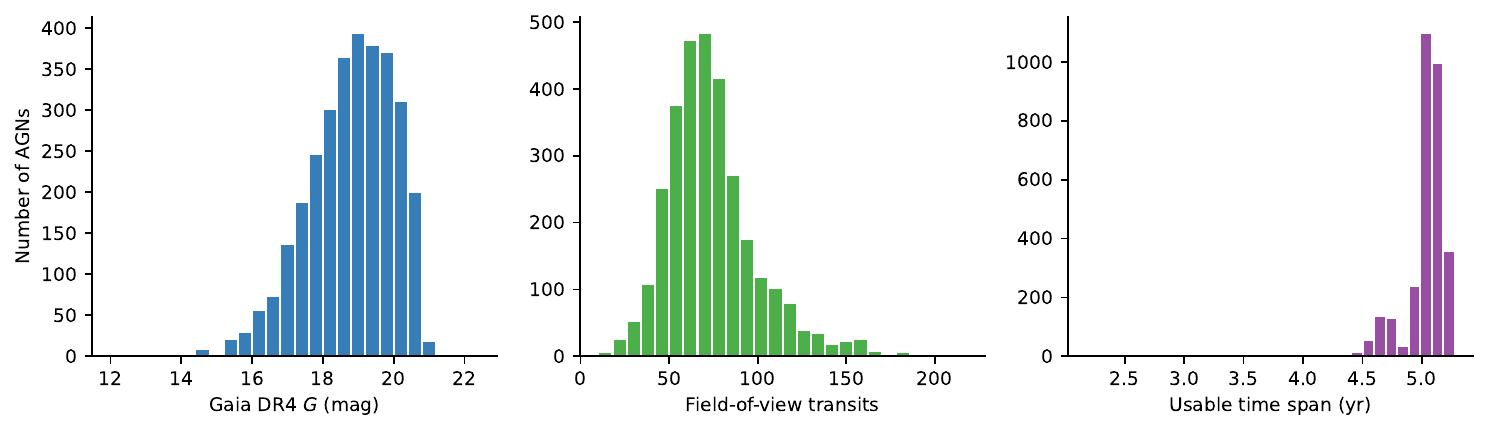}
\caption{Sample distribution of Gaia $G$, number of reconstructed field-of-view transits, and usable epoch span for the 3113 analysed S/X counterparts.}\label{fig:sample}
\end{figure*}

We retain all usable CCD records and do not average them into transit positions. CCDs are assigned to the same transit when consecutive TCB timestamps differ by less than 600 s; this rule exactly reproduces the archived transit counts for all 3113 sources. Non-finite data and non-positive AL uncertainties are excluded. The original archived fitting sample and all fits in the present work are supplied as machine-readable tables. Figure~\ref{fig:sample} shows the sample magnitude, transit count, and time coverage.

We used the defining-source indicator in the official ICRF3 S/X catalogue \citep{Charlot2020}. Of the 303 ICRF3 defining sources, 259 occur in this optically analysed sample. The remaining 2854 objects are non-defining S/X sources. The resulting selection is not a random census of AGNs and should not be used without accounting for brightness and observing geometry in population comparisons.

\section{Astrometric models and uncertainty assessment}\label{sec:method}
\subsection{AL position model and scan-angle terms}
Let $y_i$ denote the CCD AL measurement in mas, $t_i$ its TCB-derived Julian-year epoch, $t_0=2017.5$, and $\Delta t_i=t_i-t_0$ in years. For the scan position angle $\theta_i$, write $s_i=\sin\theta_i$ and $c_i=\cos\theta_i$. The seven-parameter model is
\begin{align}
y_i={}&s_i\left(x_0+\mu_x\Delta t_i+\tfrac12 a_x\Delta t_i^2\right)\nonumber\\
&+c_i\left(y_0+\mu_y\Delta t_i+\tfrac12 a_y\Delta t_i^2\right)
+P_i\varpi + h(\theta_i)+\epsilon_i,\label{eq:AL}
\end{align}
where $(x,y)=(\Delta\alpha\cos\delta,\Delta\delta)$ is the tangent-plane position, $P_i$ is the supplied AL parallax factor, and $\mu_x,\mu_y$ are proper motions. The $a$ values are in $\mas\,\yr^{-2}$. The standard five-parameter model sets $a_x=a_y=0$. The quadratic terms describe a finite-window change of fitted position, not a measured gravitational acceleration.

The baseline scan-angle correction is
\begin{equation}
h(\theta)=b_2\sin2\theta+c_2\cos2\theta+b_3\sin3\theta+c_3\cos3\theta .\label{eq:scan}
\end{equation}
The first harmonic cannot be separately identified from the fitted two-dimensional constant position, so it is not included. Orders 2 and 3 were used in the original pipeline as empirical controls, not as a full description of the Gaia image response. We also refit all sources after including order 4 and report the change in acceleration. The choice of these harmonics is empirical: the instrument response to an extended source need not be a simple harmonic function, and the literature gives no reason to treat orders 2 and 3 as a complete physical correction \citep{Holl2023,Rowell2021}. A larger set of harmonics can both absorb genuine variability and become correlated with the time polynomial; improvement in a fit by itself does not establish the physical origin of a signal.

All parameters in Eq.~(\ref{eq:AL}) are solved by weighted least squares from the individual CCD measurements. We repeat the fits using fixed zero parallax (four versus six physical astrometric parameters) while keeping the same scan terms. This is a systematic check: although extragalactic parallax is negligible physically, allowing a fitted parallax may absorb seasonal errors. Neither choice is assumed superior before examining the data.

\subsection{Covariances and the meaning of the curvature amplitude}
For each source, the inverse of the weighted normal matrix gives a formal covariance conditional on independent CCD uncertainties. We also compute a transit-cluster sandwich covariance, summing the score vectors within each transit and applying the usual finite-number-of-clusters factor. Both $2\times2$ acceleration covariance blocks, including their off-diagonal terms, are included in the electronic table. A cluster sandwich does not account automatically for correlations between different transits, so the resulting standard errors are not treated as fully calibrated discovery uncertainties.

We report $A=(a_x^2+a_y^2)^{1/2}$. Because $A$ is non-negative, its observed distribution has a positive noise bias even for sources with zero intrinsic curvature. For an ideal symmetric interval of length $T$, the quadratic displacement at either endpoint relative to the tangent at the centre is
\begin{equation}
D_{\rm end}=\frac{AT^2}{8},\qquad
\mathrm{RMS}_{\rm detrended}=\frac{AT^2}{\sqrt{720}} .\label{eq:geom}
\end{equation}
The second expression follows after removing the best-fitting constant and linear terms under uniform time sampling. Neither expression incorporates the actual Gaia scan geometry and parameter correlations, which are handled by the fitted model and covariance table. We use $D_{\rm end}$ as a transparent descriptive scale, not as an observed two-dimensional epoch displacement.

A simple physical example clarifies the interpretation. If an unresolved optical source contains a fixed component and a jet component separated by $\boldsymbol d(t)$, its photocentre is $\boldsymbol r(t)=\eta(t)\boldsymbol d(t)$, where $\eta$ is the fractional jet flux. Then
\begin{equation}
\ddot{\boldsymbol r}=\ddot\eta\,\boldsymbol d+2\dot\eta\,\dot{\boldsymbol d}+\eta\,\ddot{\boldsymbol d}.\label{eq:photo}
\end{equation}
Flux changes can therefore yield curved photocentre trajectories even when a component moves at constant velocity. Equation~(\ref{eq:photo}) is an elementary unresolved-component illustration; it does not model the Gaia LSF response to a partly resolved AGN.

\subsection{Significance tests and independent simulation checks}\label{sec:testing}
The original transit-level sign bootstrap was applied under the five-parameter plus scan-harmonic null model. With 20\,000 draws, the smallest reported probability is $1/20001$. At the 1\% Benjamini--Hochberg (BH) false-discovery-rate level \citep{Benjamini1995}, the first ordered threshold for 3113 sources is $3.21\times10^{-6}$, below that resolution. Moreover, the original independent-noise simulations found a 2.13\% rejection fraction at a nominal 1\% threshold. Increasing the number of draws alone would not correct this miscalibration.

We therefore checked another familiar approach on all the real sources: the two-parameter Wald statistic using the transit-cluster sandwich covariance (CR1). To test its null distribution, we selected 90 distinct real scan geometries, 18 from each of five magnitude intervals. For each template and each noise prescription, we generated 50 independent calibration and 50 separate validation realizations under zero acceleration. The three prescriptions are (i) independent CCD Gaussian errors with their reported uncertainties, (ii) the same errors plus a shared $0.15$ mas term per transit, and (iii) model (ii) plus an independent exponentially correlated term with $0.10$ mas standard deviation and 90-day correlation scale. These numerical choices are stress-test assumptions, not measured Gaia covariance parameters. Random seeds and simulation output are archived.

For each prescription, the 99th percentile of the 4500 calibration statistics gives a simulation-based single-test threshold. It is applied unchanged to 4500 validation draws. This procedure calibrates the test for the assumed mixture of 90 geometries; it does not establish source-by-source tail probabilities for all 3113 sources, nor does it validate an unknown inter-transit covariance. We also inject a sky-plane acceleration in 90 real geometries, randomizing its direction and drawing 40 realizations at each of three amplitudes. Crucially, the injected signals are tested with the same CR1 statistic and the independently calibrated threshold used for the corresponding null simulation.

\section{Results}\label{sec:results}

\subsection{Consistency with the published Gaia catalogue}\label{sec:cat}
\begin{figure*}
\centering\includegraphics[width=.88\textwidth]{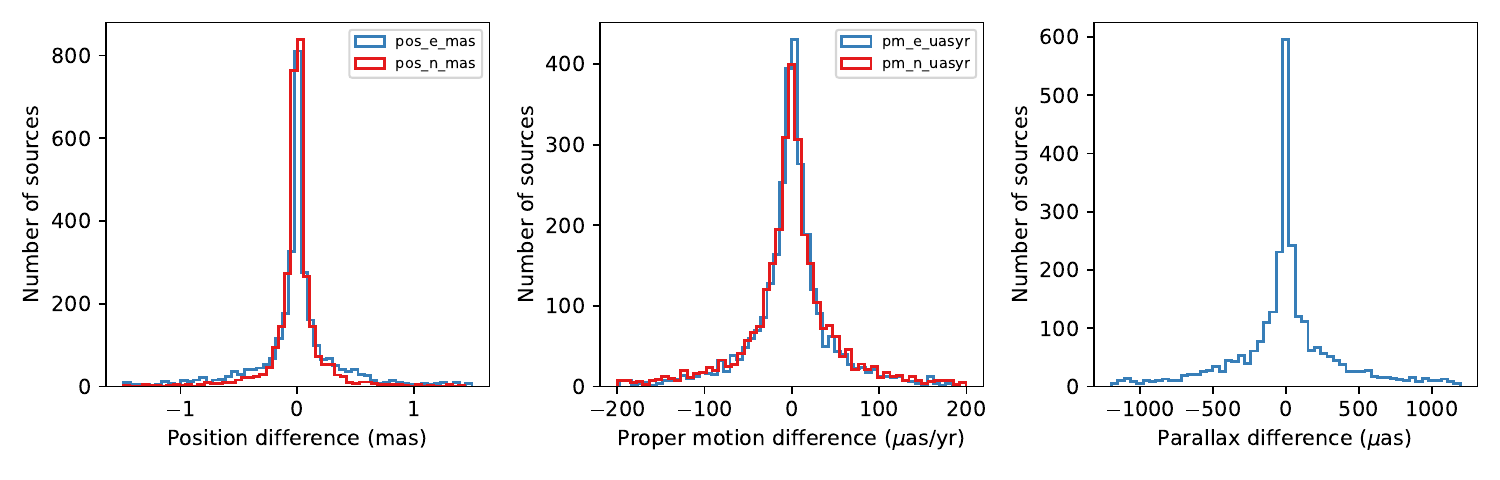}
\caption{Differences between our five-parameter AL refits and the DR4 catalogue: fitted reference-epoch positions (left), proper motion (middle), and parallax (right). Blue and red denote the east and north components where applicable. Display ranges omit the most extreme tails; the machine table retains all values.}\label{fig:catalog}
\end{figure*}

The five-parameter AL solutions, including the baseline scan-harmonic terms, were also compared with the corresponding DR4 catalogue parameters. The median coordinate differences at J2017.5 are $-0.0004$ mas in east and $-0.0006$ mas in north, with median absolute deviations (MADs) of 0.102 and 0.050 mas. The corresponding proper-motion median differences are $+0.037$ and $-0.083\,\mu\mathrm{as}\,\yr^{-1}$, with MADs of 17.9 and 21.4 $\mu\mathrm{as}\,\yr^{-1}$. The parallax difference has median $-0.419\,\mu\mathrm{as}$ and MAD $156\,\mu\mathrm{as}$. Figure~\ref{fig:catalog} also shows the non-Gaussian tails. The refit and catalogue solutions use overlapping observations and different nuisance modelling, so agreement is an internal consistency check, not an external astrometric accuracy test.

\subsection{Observed optical curvature estimates}\label{sec:acc}
\begin{figure*}
\centering\includegraphics[width=.90\textwidth]{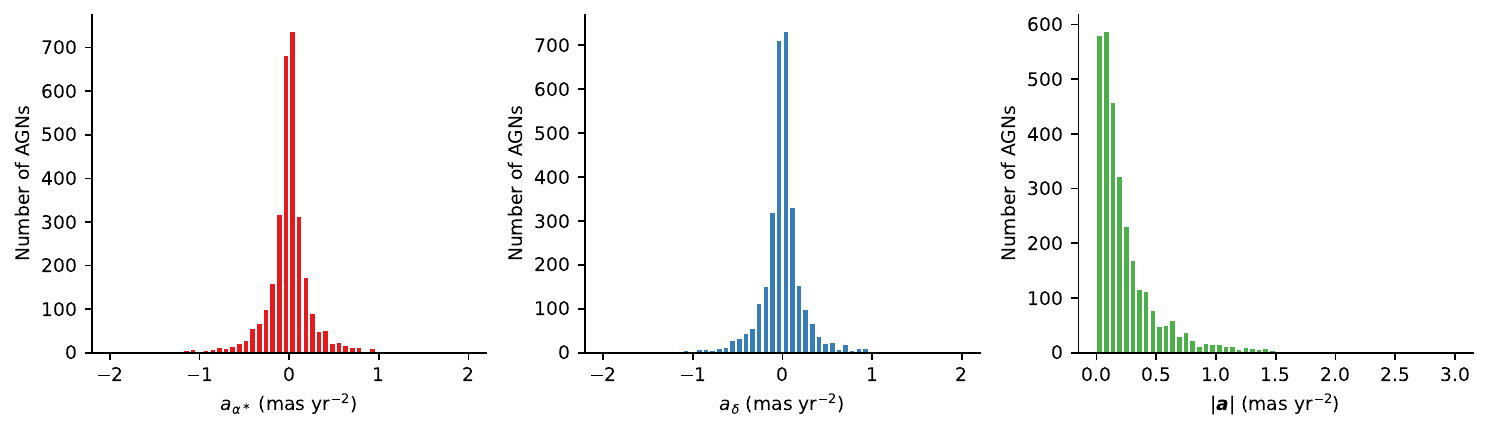}
\caption{Distribution of the two fitted scan-controlled angular-acceleration components and their positive-definite vector amplitude. The plotted range excludes long tails for readability; the electronic table retains every value and covariance.}\label{fig:acc}
\end{figure*}

All 3113 independent raw-CCD refits reproduce the archived scan-controlled acceleration components to numerical precision, and all reconstructed transit counts agree with the earlier analysis. Figure~\ref{fig:acc} shows the fitted components and the non-negative amplitude. The median $A$ is $0.157\,\mas\,\yr^{-2}$; its 90th percentile is $0.651\,\mas\,\yr^{-2}$. The corresponding geometric $D_{\rm end}$ values are $0.497$ and $1.992$ mas, using the actual usable span of each source. These are \emph{observed fit-amplitude distributions}, broadened by formal errors, scan geometry, and possible systematics. They must not be read as intrinsic AGN acceleration distributions.

\begin{figure}
\centering\includegraphics[width=\columnwidth]{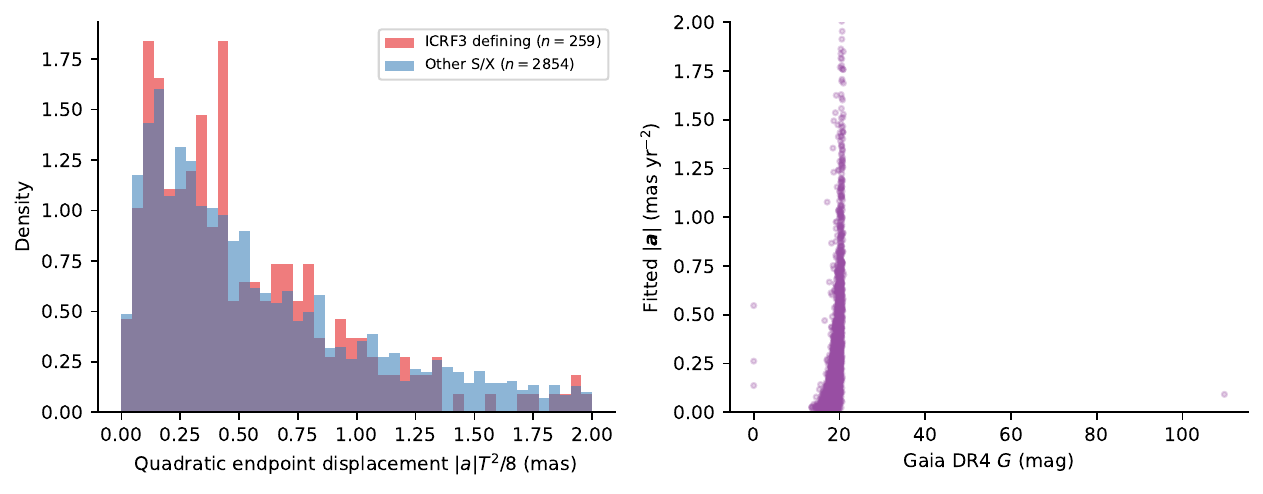}
\caption{Distribution of the model-derived quadratic endpoint displacement for defining and non-defining S/X sources (left) and fitted acceleration amplitude versus magnitude (right). Non-negative amplitude estimates include noise bias.}\label{fig:stable}
\end{figure}

Within the 259 defining sources, the median fitted amplitude is $0.138\,\mas\,\yr^{-2}$, compared with $0.159\,\mas\,\yr^{-2}$ for the other 2854 S/X sources (Fig.~\ref{fig:stable}). Defining sources are also typically brighter and better observed in this sample, so this descriptive comparison does not prove that their physical photocentres are more stable. Better constrained, small fitted amplitudes provide candidates for a \emph{reference-source quality assessment}, not a guarantee that the source is inertial.

\subsection{Dependence on parallax and scan modelling}\label{sec:robust}
The two matched-parallax solutions show substantial agreement for most sources. The median change in acceleration when parallax is fixed to zero is $0.0208\,\mas\,\yr^{-2}$ (90th percentile $0.125\,\mas\,\yr^{-2}$). Adding a fourth scan-angle harmonic instead changes the acceleration vector by a median $0.0287\,\mas\,\yr^{-2}$ (90th percentile $0.180\,\mas\,\yr^{-2}$). Removing scan-angle controls altogether produces a larger median change of $0.0564\,\mas\,\yr^{-2}$. Thus neither fixing parallax nor adding more scan harmonics is harmless for every source. These comparisons describe model sensitivity; they do not identify an objectively correct harmonic order.
\begin{figure}
\centering\includegraphics[width=\columnwidth]{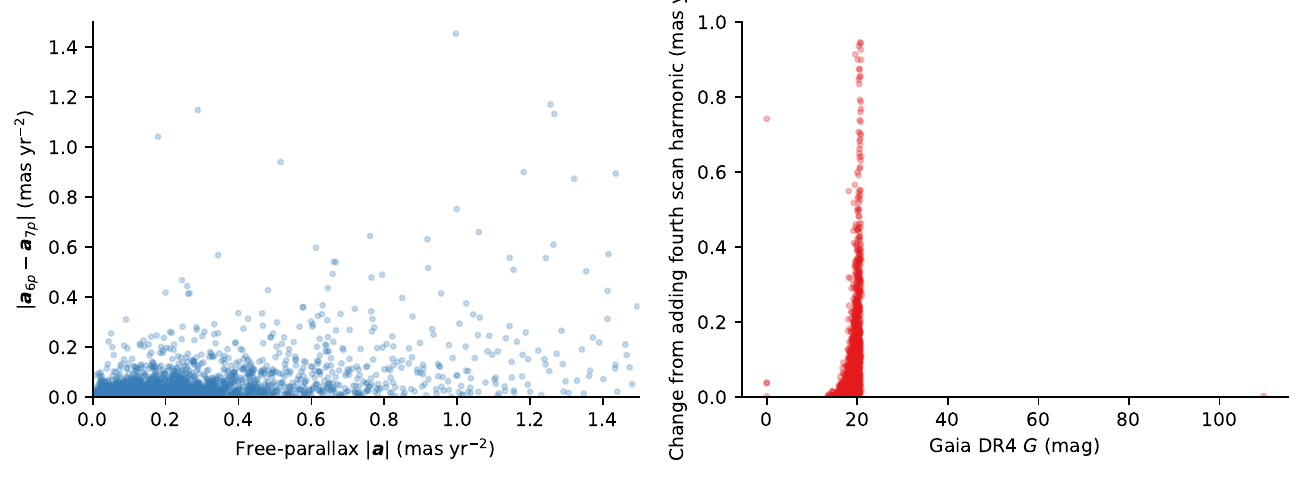}
\caption{Sensitivity of fitted acceleration to parallax treatment (left) and inclusion of a fourth scan-angle harmonic (right). Values are differences between models fitted to the same CCDs.}\label{fig:models}
\end{figure}

\subsection{What the significance tests support}\label{sec:prob}
\begin{figure}
\centering\includegraphics[width=\columnwidth]{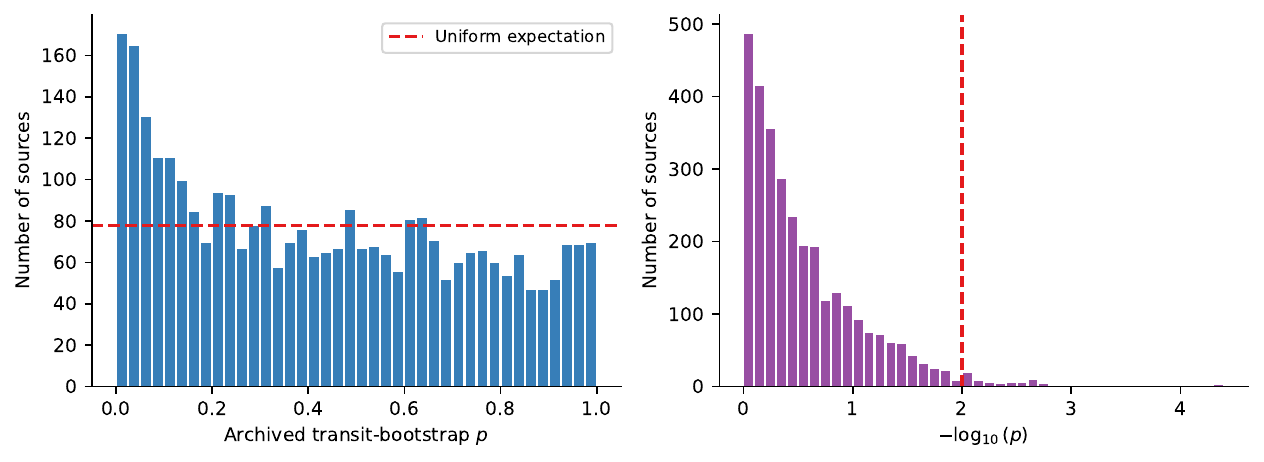}
\caption{Archived 20\,000-draw transit-bootstrap probabilities. The dashed line in the left panel is the uniform-null expectation; an excess of small probabilities is not itself a detection when the test is miscalibrated.}\label{fig:p}
\end{figure}

The archived scan-controlled bootstrap reports 336 sources with nominal $p<0.05$, 81 with $p<0.01$, and 11 with $p<0.001$. No source passed the archived full-sample BH procedure at a target FDR of 1\%. These figures are retained for reproducibility but the probabilities were not shown to be calibrated, so the 81 sources cannot be treated as discoveries. Figure~\ref{fig:p} shows the full distribution.

\begin{figure*}
\centering\includegraphics[width=.80\textwidth]{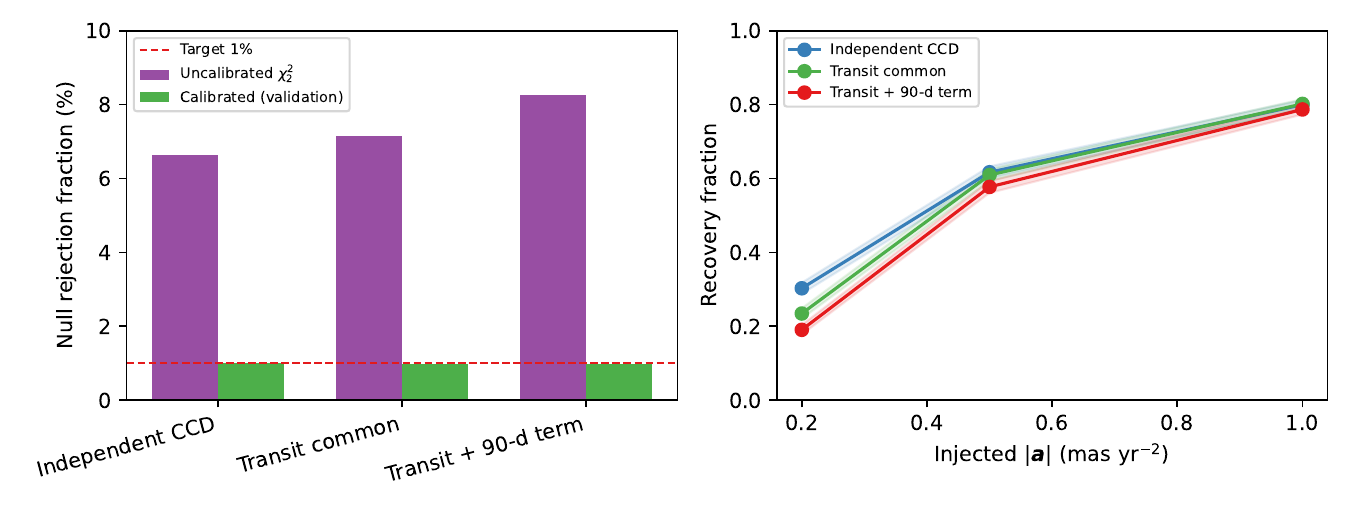}
\caption{Calibration with 90 real observing geometries. Left: false rejection fractions for a nominal $\chi^2_2$ CR1 test and a threshold estimated from separate simulations. Right: acceleration-recovery fractions using those same simulation-calibrated CR1 thresholds, with binomial 95\% intervals. All three error prescriptions are hypothetical and are not a measured Gaia noise model.}\label{fig:sims}
\end{figure*}

The new independent null simulations reveal that an uncorrected $\chi^2_2$ reference for the CR1 Wald statistic also fails for these data geometries: the observed simulated rejection fractions at nominal $p<0.01$ are 6.64\%, 7.16\%, and 8.27\% for the three assumed noise prescriptions. By contrast, the independently calibrated thresholds yield held-out validation rates of 1.00\%, 0.98\%, and 0.98\%, respectively. The 95\% exact binomial interval for the first validation rate is 0.73--1.34\%. This supports calibration of the \emph{specified simulated experiment}, not a universal null model for Gaia. Figure~\ref{fig:sims} gives the comparison, while the thresholds and validation counts are archived.

Applying the three pooled, simulation-derived 1\% thresholds to the observed all-source CR1 statistics gives 18, 21, and 13 threshold exceedances, respectively. These are diagnostic counts, not discoveries: the empirical null distribution depends on the selected templates and assumed noise. Source-specific tail calibration and any multiple-testing claim remain unresolved. In particular, neither the old bootstrap probabilities nor the nominal CR1 $\chi^2$ probabilities should be put into a BH procedure as if they were uniform under the true null.

\subsection{Sensitivity to smooth non-linearity}\label{sec:sens}
Table~\ref{tab:power} gives the recovered fractions in 3600 injections per amplitude and assumed noise model. At $A=0.5\,\mas\,\yr^{-2}$, for example, power is 0.617, 0.609 and 0.577 in the three scenarios. At $A=0.2\,\mas\,\yr^{-2}$, the results are 0.303, 0.234 and 0.190. Thus test sensitivity is strongly dependent on how the error correlations are represented. These are sensitivity estimates \emph{under stated simulated noise}, and cannot be used to infer a population occurrence fraction or upper limit for real AGNs. They improve upon using an ideal-independent-noise detection calculation for a different test.
\begin{table}
\caption{Recovery fractions for the same CR1 statistic used in the null calibration. Each entry uses 3600 simulated injections and a separately calibrated threshold.}
\label{tab:power}\centering\small
\begin{tabular}{rrrr}
\toprule
$A$ (mas yr$^{-2}$) & CCD only & + transit & + time corr.\\
\midrule
0.2 & 0.303 & 0.234 & 0.190\\
0.5 & 0.617 & 0.609 & 0.577\\
1.0 & 0.800 & 0.802 & 0.787\\
\bottomrule
\end{tabular}
\end{table}

\subsection{Individual CCD observations}\label{sec:examples}
\begin{figure*}
\centering\includegraphics[width=.96\textwidth]{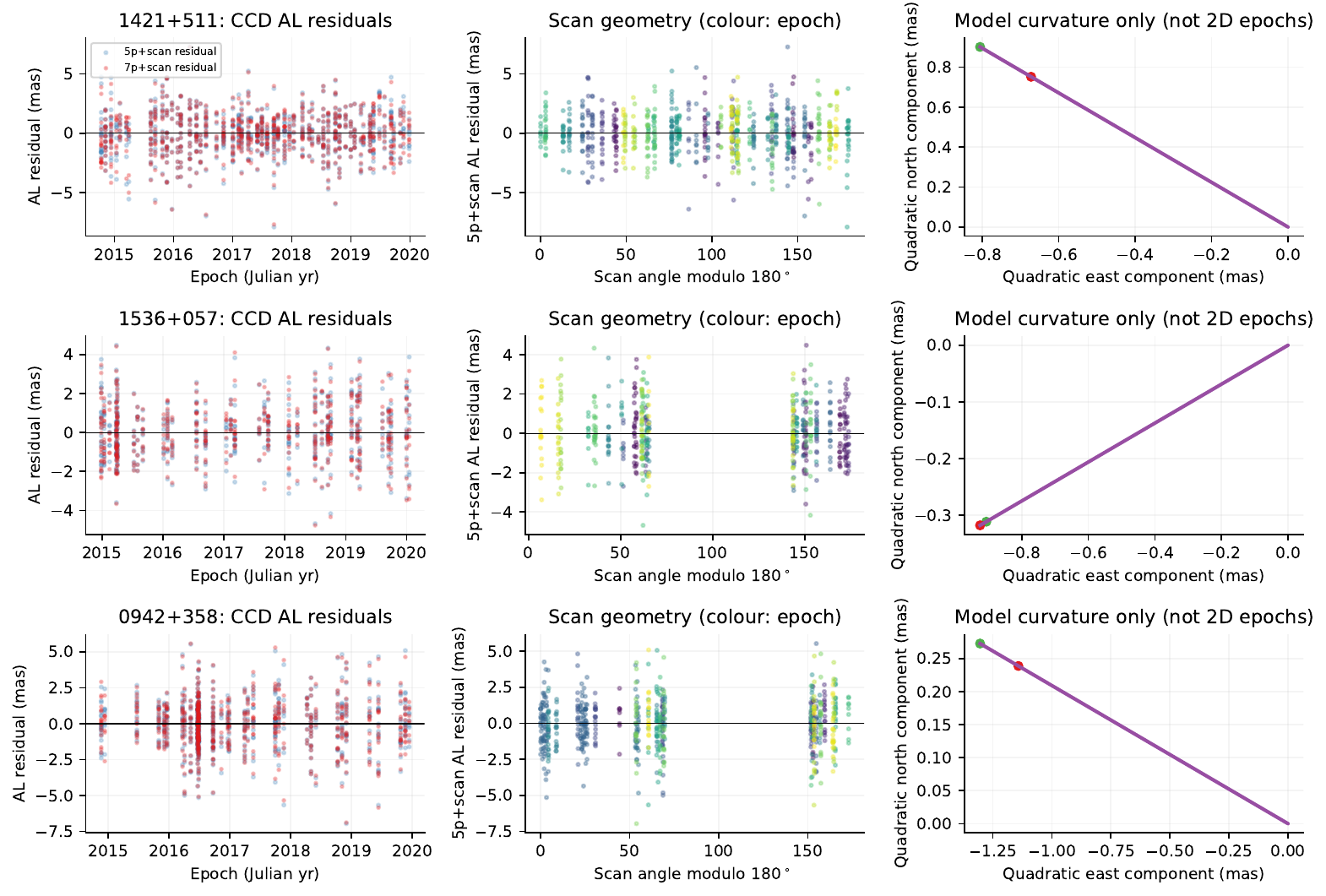}
\caption{Real CCD AL astrometry for three inspection candidates. Left: CCD residuals versus time after five-parameter and seven-parameter fits with the same scan harmonics. Middle: five-parameter residual versus scan angle. Right: the fitted quadratic component in sky coordinates; this is a model curve, not a two-dimensional observation series.}\label{fig:epochs1}
\end{figure*}

\begin{figure*}
\centering\includegraphics[width=.96\textwidth]{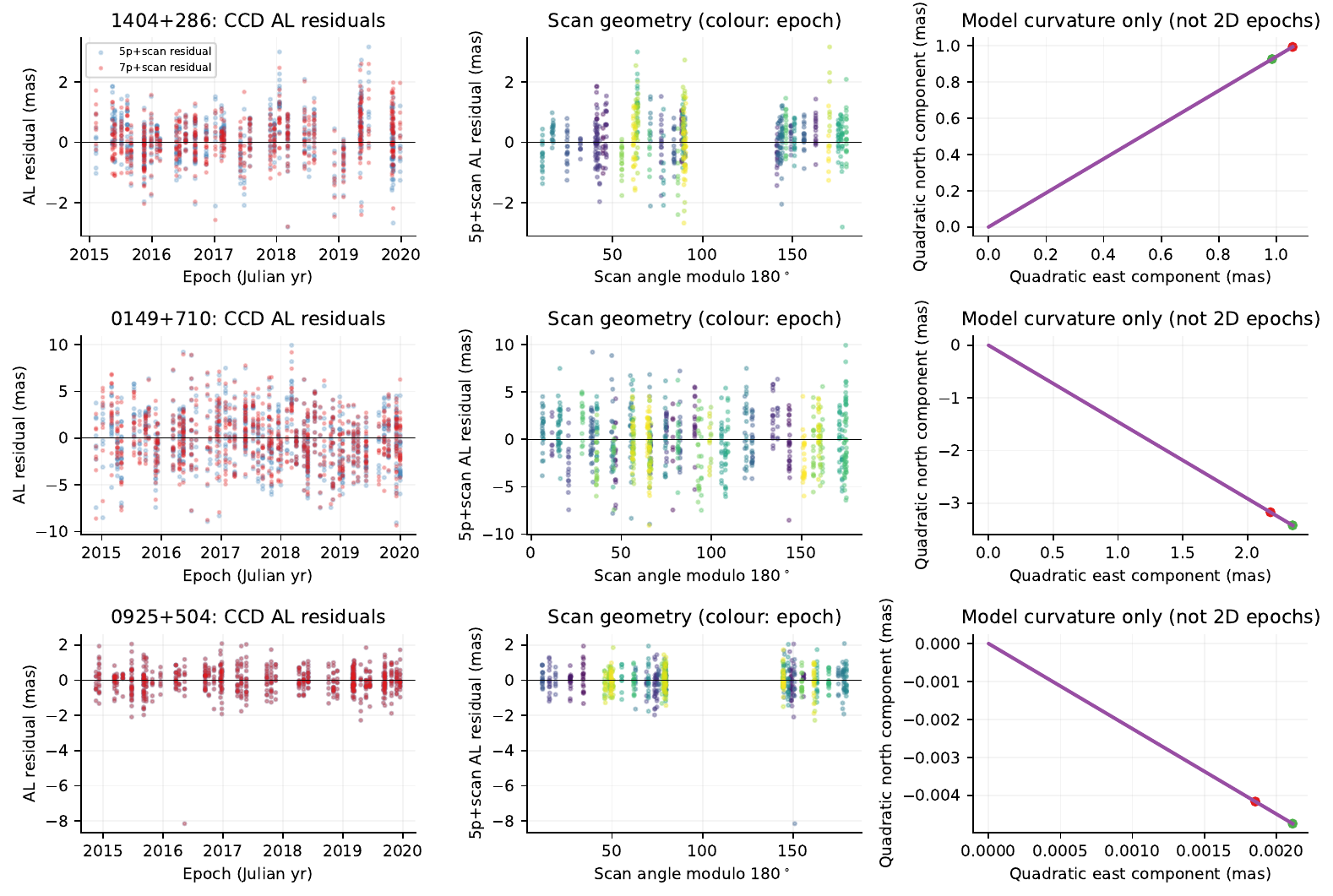}
\caption{Same as Fig.~\ref{fig:epochs1}, for two further complex sources and one low-curvature comparison source. The panels use the actual CCD observations of each object, without transit averaging.}\label{fig:epochs2}
\end{figure*}

To show what is measured rather than only reporting fitted coefficients, Figs.~\ref{fig:epochs1} and \ref{fig:epochs2} display the actual AL residuals and their dependence on scanning direction for six sources. The first five were previously identified for closer inspection: 1421+511, 1536+057, 0942+358, 1404+286, and 0149+710. The sixth is a bright, well-sampled source with a small fitted acceleration, included as a descriptive control. The left panels compare residuals of the standard and quadratic fits; the middle panels show the viewing-angle dependence. The right panels show \emph{the model quadratic term only} in the two-dimensional sky plane, because the CCD AL measurements are one-dimensional projections taken at different scan directions. None of these displays turns the nominal statistical candidates into confirmed astrometric accelerations.

\begin{table*}
\caption{Five sources selected for visual inspection, not confirmed non-linear detections. Uncertainties shown are the transit-cluster CR1 standard errors, which have not been established as calibrated source-specific confidence intervals. The last column gives the original uncalibrated bootstrap $p$-value.}
\label{tab:candidates}\centering\scriptsize
\begin{tabular}{llrrrrrr}
\toprule
IERS name & Gaia DR3 source ID & $G$ & $N_{\rm tr}$ & $a_x$ (mas yr$^{-2}$) & $a_y$ (mas yr$^{-2}$) & $D_{\rm end}$ (mas) & archived $p$ \\
\midrule
1421+511 & 1604704480205457280 & 18.52 & 87 & $-0.217\pm0.065$ & $+0.243\pm0.100$ & 1.11 & 0.00060 \\
1536+057 & 4428135441368487040 & 18.42 & 59 & $-0.287\pm0.074$ & $-0.098\pm0.066$ & 0.97 & 0.00055 \\
0942+358 & 796381911292572928 & 18.58 & 72 & $-0.381\pm0.091$ & $+0.080\pm0.062$ & 1.25 & 0.00070 \\
1404+286 & 1452581029251399296 & 16.54 & 76 & $+0.343\pm0.084$ & $+0.322\pm0.089$ & 1.40 & 0.00005 \\
0149+710 & 522264797678448000 & 18.66 & 99 & $+0.697\pm0.225$ & $-1.015\pm0.216$ & 4.00 & 0.00005 \\

\bottomrule
\end{tabular}
\end{table*}

\section{Implications for ICRF3 optical counterparts}\label{sec:frames}
A catalogue reference-source assessment needs to know not only whether a quadratic term is formally preferred, but whether omitting it changes the standard astrometric parameters used in reference-frame work. In our matched five- and seven-parameter fits, the median position shift at J2017.5 is $0.173$ mas (90th percentile $0.754$ mas), the median proper-motion vector shift is $0.0228\,\mas\,\yr^{-1}$ (90th percentile $0.158$), and the median absolute parallax shift is $0.0531$ mas. These are differences between correlated fitted models of the same observations, not independent errors relative to the true AGN positions.
\begin{figure*}
\centering\includegraphics[width=.90\textwidth]{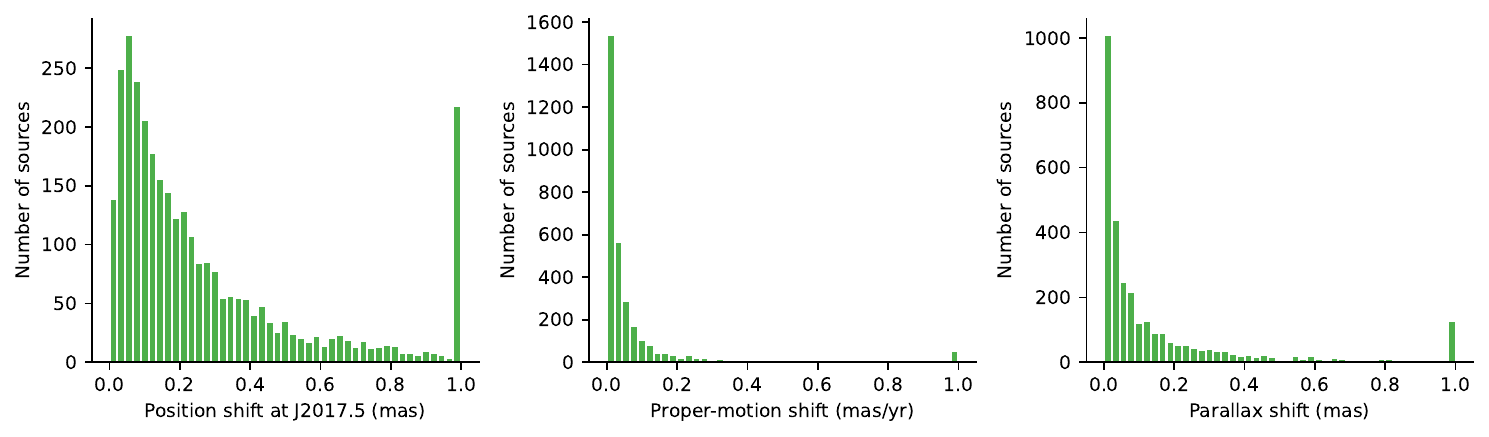}
\caption{Changes in position, proper motion, and parallax between matched five- and seven-parameter fits. Values above the plotted range are clipped in the histograms only; they remain in the machine-readable results.}\label{fig:impact}
\end{figure*}

For a linear observational model whose omitted term is $Z\boldsymbol a$, the conditional expectation of the fitted linear coefficients obeys
\begin{equation}
E(\widehat{\boldsymbol\beta}_{5p})-\boldsymbol\beta
=(X^TWX)^{-1}X^TWZ\boldsymbol a,\label{eq:bias}
\end{equation}
when the observation errors have zero mean and the fitted weighting is fixed. This identity explains why an unmodelled curvature term can be absorbed partly into position, parallax, and proper motion. It does not prove that the measured differences in Fig.~\ref{fig:impact} are genuine astrophysical biases.

For an additional frame-oriented diagnostic, we fit a three-axis small rotation to the \emph{difference} between seven- and five-parameter optical positions. The full sample gives $(0.5,25.9,17.4)\,\mu\mathrm{as}$ in our $\boldsymbol\epsilon\times\boldsymbol r$ convention, with source-bootstrap standard errors $(11.5,40.3,26.4)\,\mu\mathrm{as}$. The 259 defining sources give $(9.7,-44.1,15.9)\,\mu\mathrm{as}$, with errors $(26.8,24.3,34.2)\,\mu\mathrm{as}$. These estimates use uniform source weights and represent model sensitivity rather than an independent Gaia--ICRF3 orientation measurement. They do not establish a frame rotation due to physical AGN acceleration. Corresponding machine-readable results and the orientation design matrix construction are available with the code.

\section{Discussion}\label{sec:discussion}
\subsection{What constitutes an optically stable reference source?}
A small fitted acceleration is not enough: the measurement can have little sensitivity to real curvature, and non-quadratic changes may be missed. A useful practical assessment must consider observation count, time span, error covariance, scan-angle dependence, morphology, and possible flux variability. Our electronic table provides the quantities needed for such selection without imposing a premature ``stable'' versus ``unstable'' class. The non-linear amplitude, its two-dimensional covariance, and the differences between astrometric models are complementary quality diagnostics. They should not be collapsed into a single threshold before the relevant false-positive behaviour has been validated.

An astrophysical optical change could arise from varying flux ratios, moving unresolved components, a changing host contribution or more complex source structure \citep{Popovic2012,Hwang2020,Carnerero2023}. Prior VLBI--\textit{Gaia} studies demonstrate that the direction of an optical--radio position offset can provide a useful, but not unique, clue to source structure \citep{Kovalev2017,Plavin2019,Plavin2022}. The optical-structure hypothesis may be explored with morphology, photometry, and jet geometry, but the present AL data and significance calibration cannot assign an individual target to a particular physical mechanism. We therefore leave detailed source classifications and matched VLBI epoch comparisons to further work rather than inventing redshifts, classifications, or radio-jet positions absent from this data analysis.

\subsection{The important statistical limitation}
The nominal numbers of small $p$-values cannot be interpreted without a reliable null distribution. The original bootstrap can over-reject even under independent noise, and the apparent remedy of a simple sandwich covariance with an asymptotic $\chi^2$ reference is also insufficient for these particular observing geometries. Independently calibrated simulations give the requested controlled comparison between a specified null and signal injections, but the results apply to the selected hypothetical covariance models only. In particular, effects shared across many field-of-view transits may not be represented by them. We do not infer a secure individual-AGN acceleration or a model-independent upper bound on the AGN fraction with non-linear optical motion.

The new data nevertheless provide a concrete advance over a catalogue-only stability assessment: we can quantify the distribution of curvature estimates, isolate which fitted astrometric parameters change when curvature is allowed, identify the actual defining sources, test parallax and scanning choices, and show individual CCD residuals. Such results make it possible to design a better-calibrated search and to identify sources where independent optical or VLBI observations would be most informative.

\section{Conclusions}\label{sec:conclusions}
We refitted the Gaia DR4 individual-CCD AL measurements of 3113 ICRF3 S/X counterparts and obtained the following results:
\begin{enumerate}
\item The median fitted angular-acceleration amplitude is $0.157\,\mas\,\yr^{-2}$, corresponding to $0.497$ mas for the illustrative geometric endpoint displacement. Both distributions are affected by noise and model selection.
\item Fixing parallax or changing the order of the scan-angle harmonics modifies some acceleration estimates. The median differences are $0.0208$ and $0.0287\,\mas\,\yr^{-2}$ for fixed parallax and an added fourth harmonic, respectively.
\item Adding the two quadratic terms changes the fitted reference-epoch position by a median of $0.173$ mas and proper motion by $0.0228\,\mas\,\yr^{-1}$. The sample contains 259 ICRF3 defining sources, whose measured amplitude distribution can be compared with that of the other counterparts.
\item Neither the original bootstrap nor an uncalibrated $\chi^2$ test with the transit-cluster covariance supports secure single-source discoveries. In separate null simulations, calibrated and independently validated rejection rates are approximately 1\%. The same tests give 0.19--0.30 recovery at $0.2\,\mas\,\yr^{-2}$, depending on the assumed noise.
\end{enumerate}
The epoch observations provide useful, quantitative diagnostics for the optical stability of radio-frame sources. Confirming individual non-linear photocentre motions requires a better established Gaia time-correlated error model, alongside independent astrophysical observations.

\begin{acknowledgements}
This work was supported by the National Key R$\&$D Program of China (Grant No. 2025YFA1614104), the National Natural Science Foundation of China (Grant No. 12673081), the Strategic Priority Research Program of the Chinese Academy of Sciences (Grant No. XDA0350205), the Talent Program of the Shanghai Branch of the Chinese Academy of Sciences (Grant No. CASSHB-QNPD-2023-016), the International Partnership Program of the Chinese Academy of Sciences (Grant No. 018GJHZ2025032FN). This study uses data from the European Space Agency mission \textit{Gaia}, processed by the Gaia Data Processing and Analysis Consortium (DPAC), and positions from ICRF3. 
\end{acknowledgements}

\section*{Data availability}
The complete 3113-source fit and covariance tables, simulation statistics, plotting scripts, and documented inputs are supplied in the accompanying research archive. The original Gaia DR4 epoch astrometry is available from the Gaia archive, and ICRF3 S/X positions from the IERS ICRF3 release. The source IDs and exact file checksums are recorded in the companion documentation.


\end{document}